\documentclass[11pt]{article}
\usepackage[letterpaper,margin=1in]{geometry}

\usepackage[T1]{fontenc}
\usepackage{lmodern}
\usepackage{amsmath,amssymb}
\usepackage{graphicx}
\usepackage{xcolor}
\usepackage{array}
\usepackage{booktabs}
\usepackage{tabularx}
\usepackage{tikz}
\usepackage{dsfont}
\usepackage{float}
\usepackage{multirow}
\usepackage{flafter}
\usepackage[numbers,sort&compress]{natbib}
\usepackage{authblk}
\usepackage[colorlinks=true,allcolors=blue]{hyperref}
\newcommand{\citeA}{\citet}
\usetikzlibrary{arrows.meta,positioning}
\graphicspath{{figures/}}

\definecolor{mpcBlue}{HTML}{0072B2}
\definecolor{ppoOrange}{HTML}{C05400}

\title{Reinforcement Learning Can Prevent Regime Transitions in Idealized Atmospheric Models Without Forecasts During Control}

\author[1,*]{Pumeng Lyu}
\author[1]{Nicholas Chin}
\author[1,2]{James Franke}
\author[1]{Dorian S. Abbot}

\affil[1]{Department of the Geophysical Sciences, University of Chicago, Chicago, IL, USA}
\affil[2]{Climate Systems Engineering initiative, University of Chicago, Chicago, IL, USA}
\date{}

\begin{document}
\maketitle
\begingroup
\renewcommand{\thefootnote}{\fnsymbol{footnote}}
\footnotetext[1]{Corresponding author: Pumeng Lyu, \href{mailto:plyu9@uchicago.edu}{plyu9@uchicago.edu}.}
\endgroup

\begin{abstract}
Practical control of weather has long been a technological dream. Transitions between distinct dynamical regimes, common in atmospheric systems and often of critical importance to human society, represent an ideal target for prediction and control. Most current control methods are based on model predictive control (MPC). These methods optimize perturbations added to the system using forecast models at every control step. The computing time thus grows with control length and model complexity. An alternative is to apply reinforcement learning (RL) to instead learn, from the system directly or a model of it, a policy that maps input states to control actions. Once trained, the policy applies a control action directly without repeated optimization. Here we apply both control methods to the Lorenz--63 model and the stochastic Holton--Mass model of stratospheric dynamics. In the Lorenz--63 model we prevent transitions between lobes of the strange attractor and in the Holton--Mass model we prevent transitions between metastable states; these transitions crudely represent sudden stratospheric warmings. With enough training, RL learns a policy that prevents all regime transitions with small perturbation actions at the scale of forecast uncertainty. MPC also prevents all transitions if its forecast horizon is long enough. During control, RL is about 80 times faster than MPC in Lorenz--63 and 760 times faster in Holton--Mass. Our results suggest that reinforcement learning can be a practical alternative to model predictive control when the simulation model is expensive to run and control is needed for a long time.
\end{abstract}

\section{Introduction}
\label{sec:intro}

The ability to control weather would be economically valuable and has the potential to reduce human suffering~\cite{willoughby1985,hoffman2002}. Doing so practically is difficult because weather is a chaotic system that is highly sensitive to small perturbations~\cite{lorenz1963, lorenz1969} and imperfectly observed.  \citeA{ott1990}, however, showed that it is possible to control a chaotic system by stabilizing it onto an unstable periodic orbit (UPO) with regular small perturbations that cancel deviations from the UPO. \citeA{tziperman1997controlling} later used this method to regularize the period of the El Ni\~no--Southern Oscillation in the Zebiak--Cane model~\cite{zebiak1987model}. This suggests that it might, in principle, be possible to control the weather.

A number of strategies have been proposed for controlling weather. First, an action can be minimized to solve for minimal perturbations along a path to steer toward a desired state, typically using gradient descent with an adjoint model \cite{hoffman2002,hoffman2006,plotkin2019}. Second, model predictive control (MPC) \cite{mayne2000,rawlings2017} uses a model to predict the system response over a finite forecast horizon and optimizes a sequence of future perturbations to meet the control goal, then applies the first solved-for perturbation. This process is then repeated at regular intervals. Third, reinforcement learning (RL) can be used to learn a control policy as a function of position in state space, and potentially state space history. RL learns the policy up front through trial and error either on a model or the system itself, then is cheap to deploy once trained. In this paper we will focus on MPC and RL.

MPC is an example of decision-time planning, which plans perturbations from the current state at each control step~\cite{suttonbarto2018,hamrick2021}. It has been used in industry since the 1970s~\cite{richalet1978,garcia1989,qin2003}.  For weather control, methods based on MPC have been applied to low-dimensional chaotic systems~\cite{miyoshi2022,kawasaki2024,kurosawa2025}, numerical weather prediction models~\cite{higuchi2025,qiu2026,sawada2026}, and AI weather models~\cite{huang2026,ueyama2026}. MPC can be highly effective, but has two main disadvantages: (1) it is entirely dependent on the fidelity of the model and (2) it can be computationally costly. The issue of computational cost is particularly acute if we envision deploying MPC operationally, where a decision must be made before the state of the atmosphere changes too much. Since high-fidelity models tend to be more computationally expensive, these two disadvantages interact in a way that may challenge the utility of MPC as a method of controlling the actual weather. 

RL is an example of background planning~\cite{suttonbarto2018, hamrick2021}, in which a \textit{policy} that maps the current state of the system to the action that should be applied to control it is learned through some initial training process before deployment. The policy is learned by applying an action then observing the response, using a quantitative \textit{reward} to score how well the control goal is met. These rewards are used to update the policy, with the aim of increasing the total reward over time~\cite{bellman1957mdp,michie1968}. RL has been used to control fluid flows~\cite{rabault2019,beintema2020,fan2020,vignon2023} and fusion plasmas~\cite{degrave2022,seo2024}, and to navigate stratospheric balloons~\cite{bellemare2020}. It has also been applied to the Lorenz--63 model~\cite{vashishtha2020,yau2024ppo}, the Kuramoto--Sivashinsky equation~\cite{bucci2019,zeng2021}, and geoengineering~\cite{dewitt2019,quan2025}. The RL policy can be learned on the system itself, on a model of the system, or through a combination of both involving pretraining on the model and fine tuning on the system. Once the policy has been learned, it is cheap to deploy. RL therefore has the potential to address the two main disadvantages of MPC. 

In this paper we will use both MPC and RL to control the Lorenz--63 model~\cite{lorenz1963} and the Holton--Mass model of the stratospheric polar vortex~\cite{holtonmass1976}. The control goal is to prevent regime transitions, in which the system moves from one distinct region of its state space to another. For this problem the model is the same as the system being controlled, up to a stochastic realization, so MPC is likely to provide an upper limit on control effectiveness.  In both models, RL can achieve equal skill to MPC with sufficient training.  These results suggest that RL may offer an attractive alternative to MPC for weather control, which should be further developed and tested in more realistic weather models.
\section{Methods}
\label{sec:methods}

\subsection{Two Idealized Models and Their Regime Transitions}
\label{sec:testbeds}

This work studies transitions between two regimes in two idealized testbeds: the Lorenz--63 and Holton--Mass models. The transitions arise from deterministic chaos in Lorenz--63 and are driven by stochastic forcing in Holton--Mass.
Lorenz--63~\cite{lorenz1963} is a three-variable simplification of the Rayleigh--Bénard convection equations of~\citeA{saltzman1962}. 
Lorenz--63 is chaotic at a Prandtl number of $\sigma=10$, a Rayleigh number of $\rho=28$, and a geometric factor of $\beta=8/3$.
Its attractor has two lobes, one with positive $X$ and the other with negative $X$, and the state switches irregularly between them.

\citeA{holtonmass1976} developed the Holton--Mass model to study vacillation cycles, in which the stratospheric polar vortex oscillates even under steady wave forcing from below.
For a range of parameters, the model has two stable regimes, a strong and a weak vortex~\cite{yoden1987a}, and this bistability persists when the upward wave activity flux is prescribed~\cite{sjoberg2014}.
Stochastic forcing from unresolved processes, such as gravity waves, can drive transitions between the regimes, and strong-to-weak transitions qualitatively represent sudden stratospheric warmings (SSWs)~\cite{birner2008, finkel2021}.
We use the bistable parameter values and stochastic forcing structure of~\citeA{finkel2021}.
The 75 state variables are the zonal-mean zonal wind $\mathbf U$ and the real and imaginary parts of one planetary wave's streamfunction, each at 25 vertical levels.
At each integration step $\Delta t$, an independent increment $\boldsymbol\xi\sim\mathcal N(\mathbf 0,\Delta t\,\boldsymbol\Sigma)$ forces the three lowest vertical sinusoidal modes of $\mathbf U$, where $\boldsymbol\Sigma$ is the covariance per unit time.
Vortex strength is measured by $U_{30}$, the zonal-mean zonal wind 30~km above the tropopause~\cite{finkel2021, boscu2026ai}.

\subsection{Controlling the System with a Simulation Model}
\label{sec:control-problem}

In both Lorenz--63 and Holton--Mass, we denote the \textit{system} to be controlled (analogous to the real atmosphere) as $\mathbf F$ and the \textit{simulation model} (analogous to an imperfect weather forecast model) as $\hat{\mathbf F}$.  For Lorenz--63 and Holton--Mass $\mathbf F$ and $\hat{\mathbf F}$ share the same dynamical equations but differ in their stochastic terms. This difference is a simplified analog of the gap between a forecast model and the real atmosphere that likely underestimates this gap. The controller uses $\hat{\mathbf F}$ to choose perturbations to the system. At each step $t$, it observes the system state $\mathbf x_t$ and performs an action by adding a perturbation $\mathbf a_t$ to that state.
The system then evolves to the next state $\mathbf x_{t+1}$.

In Lorenz--63, the system and the simulation model are integrated with the fourth-order Runge--Kutta (RK4) method and a fixed step of $\Delta t=0.01$.
The system has no stochastic term. At each step, the simulation model adds an independent Gaussian error with standard deviation 0.1 to each of $X$, $Y$ and $Z$ to represent forecast error. The controller acts at every integration step. The control target is to keep $X>0$, so that the state stays on the lobe with positive $X$.

In Holton--Mass, the system and the simulation model are integrated with RK4 and a step of $\Delta t=0.01$~days. At each step, they receive independent realizations of the stochastic forcing $\boldsymbol\xi$, drawn from the same distribution (Section~\ref{sec:testbeds}). The controller acts once per day, or every 100 integration steps. The control target is to keep $U_{30}$ above 21.4~m~s$^{-1}$, the strong-vortex threshold of~\citeA{boscu2026ai}, and so avoid transitions to the weak vortex.
Table~\ref{tab:testbeds} lists the settings of both models.

\begin{table}[!htbp]
  \caption{Settings of Lorenz--63 and Holton--Mass}
  \label{tab:testbeds}
  \centering
  \small
  \setlength{\tabcolsep}{12pt}
  \begin{tabular}{@{}lcc@{}}
    \toprule
                            & Lorenz--63          & Holton--Mass \\
    \midrule
    State dimension         & 3                  & 75 \\
    Integration step        & 0.01 time units    & 0.01 days \\
    \addlinespace
    \multicolumn{3}{@{}l}{\textit{Stochastic term}} \\
    \quad System            & none               & 3 wind modes \\
    \quad Simulation model  & Gaussian, SD 0.1   & 3 wind modes \\
    \addlinespace
    \multicolumn{3}{@{}l}{\textit{Control}} \\
    \quad Interval          & 0.01 time units    & 1 day \\
    \quad Target            & $X>0$              & $U_{30}>21.4$~m~s$^{-1}$ \\
    \bottomrule
  \end{tabular}
\end{table}

We limit the allowable size of perturbations in both testbeds in the following way. Let $\mathbf B$ denote the forecast-error covariance over one control interval.
Each perturbation must satisfy
\begin{equation}
  \sqrt{\mathbf a_t^{T}\mathbf B^{-1}\mathbf a_t}
  \leq \alpha, 
\end{equation}
where $\alpha$ is a tunable size threshold measured in forecast-error standard deviations. We set $\alpha=0.5$ for all controllers in both testbeds.

\subsection{Control Methods}
\label{sec:control-methods}

\begin{figure}[!htbp]
  \centering
  \includegraphics[width=\textwidth]{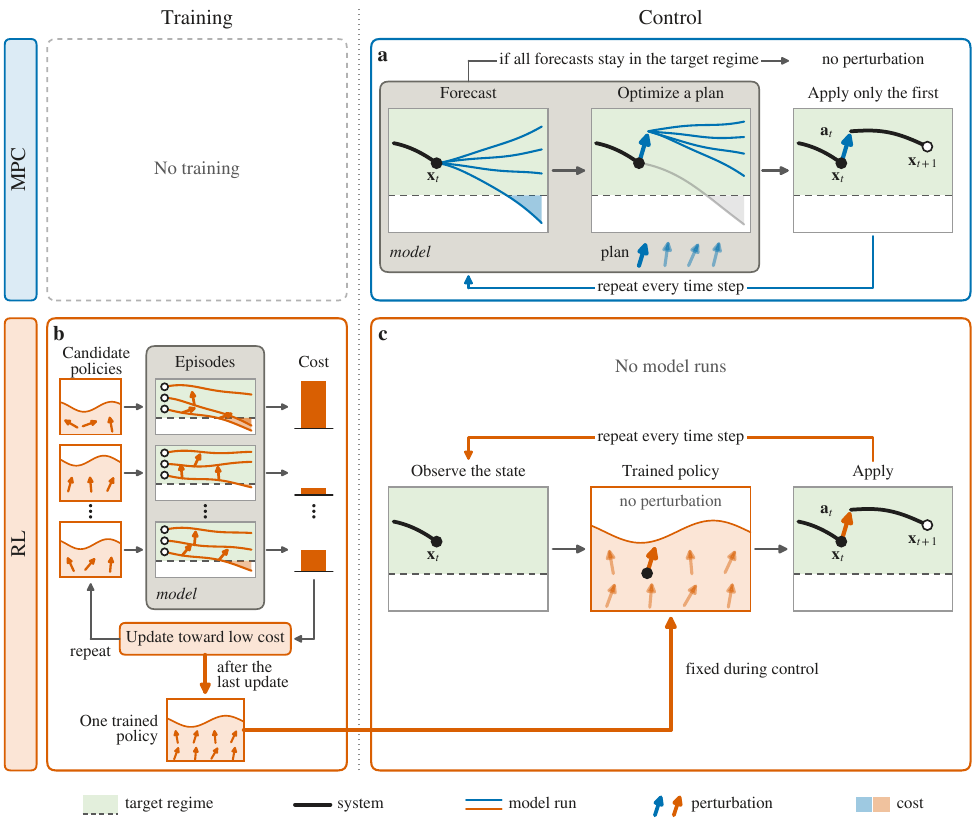}
\caption{Model predictive control (MPC) launches a series of ensembles of model simulations at every decision time step and optimizes an action based on the results. Reinforcement learning (RL) trains a policy once and then controls the system without running the model. 
    (a) At each time step, MPC runs an ensemble of $M$ forecasts over a horizon of $H$ time steps. If any forecast leaves the target regime, MPC optimizes a sequence of $H$ perturbations over ensembles of forecasts and applies only the first perturbation in the sequence.
    (b) The policy is trained before control. At each of the $\tau$ updates, every candidate policy runs $N$ episodes of $L$ time steps from sampled initial states (open circles). The policy parameters are then updated toward the candidates with low costs (bars).
    (c) During control, the policy trained in (b) maps the current state directly to a perturbation. 
    Green shading denotes the target regime, dashed lines mark its boundary, $b$, and blue and orange shading below the boundary illustrates the cost of leaving the target regime.
}
  \label{fig:concept}
\end{figure}

We compare two approaches that use the model $\hat{\mathbf F}$ for control: model predictive control (MPC) and reinforcement learning (RL) (Figure~\ref{fig:concept}).
At each control step, MPC uses model forecasts from the current system state to optimize a sequence of perturbations. RL instead learns a policy through simulated interactions with
the model $\hat{\mathbf F}$ before control begins.
During control, the trained policy selects perturbations directly from the current system state.
Both controllers optimize to reduce distance below the regime threshold using a cost
\begin{equation}
  c(\mathbf x) = \max\left(0,\, b-r(\mathbf x)\right),
  \label{eq:regime-penalty}
\end{equation}
where $r(\mathbf x)$ is the regime variable ($X$ in Lorenz--63 and $U_{30}$ in Holton--Mass)
and $b$ is its threshold ($0$ in Lorenz--63 and $21.4$~m~s$^{-1}$ in Holton--Mass).
The penalty is zero at or above the threshold and increases with the distance below it.

\subsubsection{Model Predictive Control (MPC)}
\label{sec:mpc}
At each step $t$, MPC uses the model $\hat{\mathbf F}$ to run an ensemble of $M$ forecasts from the current system state $\mathbf x_t$ over a horizon of $H$ steps~\cite{mayne2000,rawlings2017}.
These initial forecasts contain no perturbations and use independent realizations of the stochastic forcing $\{\boldsymbol \xi^{(m)}\}_{m=1,\dots,M}$. If all $M$ forecasts in the initial ensemble stay inside the target regime over the horizon, no perturbation is applied.
Otherwise, MPC optimizes over a sequence of perturbations $\mathbf A_t=(\mathbf a_{t,0},\ldots,\mathbf a_{t,H-1})$ using a series of ensembles of simulations.
For a given $\mathbf A_t$, each forecast ensemble member starts from $\hat{\mathbf x}^{(m)}_0=\mathbf x_t$ and is computed as
\begin{equation}
  \hat{\mathbf x}^{(m)}_j(\mathbf A_t)
  = \hat{\mathbf F}\!\left(
      \hat{\mathbf x}^{(m)}_{j-1} + \mathbf a_{t,j-1},\;
      \boldsymbol\xi^{(m)}_j
    \right),
  \qquad j=1,\ldots,H,
  \label{eq:mpc-forecast}
\end{equation}
where $\hat{\mathbf x}^{(m)}_j$ is the state of forecast $m$ after $j$ integration steps and $\boldsymbol\xi^{(m)}_j$ is its stochastic forcing at step $j$.
All forecasts share the same perturbation sequence $\mathbf A_t$.
We use the following ensemble-mean cost with perturbations $\mathbf A_t$,
\begin{equation}
  \bar J_t(\mathbf A_t)
  = \frac{1}{M}\sum_{m=1}^{M}
    \sum_{j=1}^{H}
    c\!\left(\hat{\mathbf x}^{(m)}_j(\mathbf A_t)\right).
  \label{eq:mpc-cost}
\end{equation}
Here $c(\cdot)$ is the distance from the threshold defined in Equation~\eqref{eq:regime-penalty}. 
MPC optimizes to find the sequence $\mathbf A_t^{*}$ that minimizes $\bar J_t$. 
Here, MPC solves each optimization with GRAMPC, an open-source toolbox for nonlinear MPC~\cite{kapernick2014,englert2019}.
GRAMPC optimizes the action sequence using projected gradient descent, with the adjoint of $\hat{\mathbf F}$.
It needs fewer model runs to optimize than sampling-based gradient-free methods~\cite{bharadhwaj2020,huang2021}. MPC then applies only the first perturbation $\mathbf a_{t,0}^{*}$ of the returned plan $\mathbf A_t^{*}$.
It repeats this procedure from the new state of the system at time step $t+1$ (Figure~\ref{fig:concept}a).
We count computational work in forward model steps.
One model step is one numerical integration step.
At each time step $t$, the forecasts that check the target regime take $MH$ model steps. We record the model steps that the GRAMPC optimizer takes during control.

\subsubsection{Reinforcement Learning (RL)}
\label{sec:rl}

Unlike MPC, RL does not run the model $\hat{\mathbf F}$ during control. Instead, it uses $\hat{\mathbf F}$ before control to train a policy $\pi_{\theta}$ with parameters $\theta$, which computes a perturbation (action) from a state~\cite{suttonbarto2018} (Figure~\ref{fig:concept}b).
Training the policy requires many short model runs, in which the model simulates the system's response to the policy. These short model runs are called \textit{episodes}.
Each episode requires an initial state.
To collect these states, we first run the system without control and save its states. We call these the training states.
Training updates the policy $\tau$ times. At each update, $N$ initial states $\mathbf x_0^{(n)}$, for $n=1,\ldots,N$, are randomly sampled from the training states. Each episode starts from one of these initial states and runs for $L$ time steps.
The policy perturbs the state as the model $\hat{\mathbf F}$ runs:
\begin{equation}
  \mathbf x_\ell^{(n)} = \hat{\mathbf F}\left(\mathbf x_{\ell-1}^{(n)} + \mathbf a_{\ell-1}^{(n)},\, \boldsymbol\xi_\ell^{(n)}\right),
  \qquad
  \mathbf a_{\ell-1}^{(n)} = \pi_\theta\left(\mathbf x_{\ell-1}^{(n)}\right),
  \qquad \ell = 1, \ldots, L,
  \label{eq:episode}
\end{equation}
where the model $\hat{\mathbf F}$ integrates one step with random forcing $\boldsymbol\xi_\ell^{(n)}$. RL therefore uses the same imperfect model $\hat{\mathbf F}$ as MPC, but uses it to run episodes and train the policy to lower the cost.
The cost at each step is the regime penalty in Equation~\eqref{eq:regime-penalty}.
During control, the trained policy stays fixed and computes the perturbation $\mathbf a_t$ directly from the system state $\mathbf x_t$ (Figure~\ref{fig:concept}c).

\begin{figure}[!htbp]
  \centering
  \includegraphics[width=\textwidth]{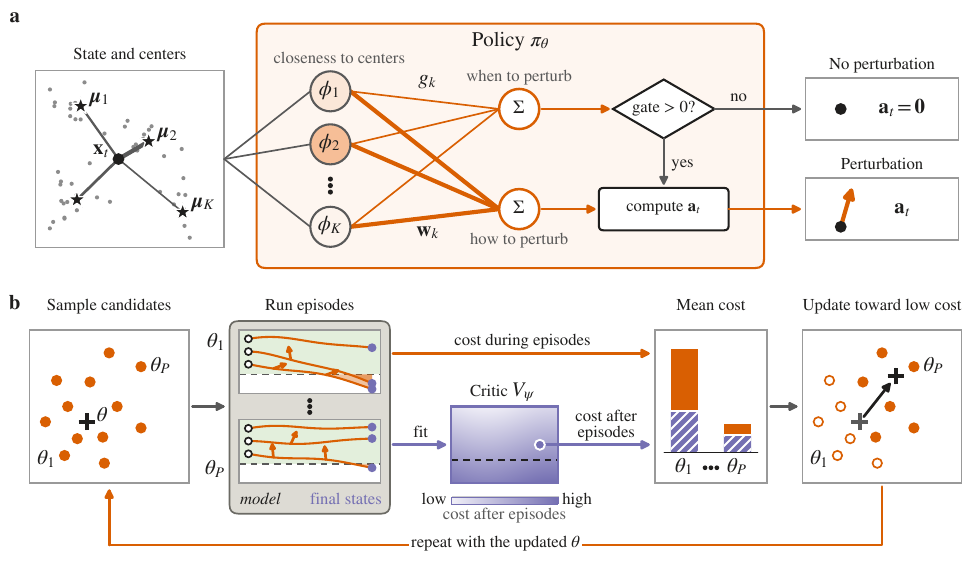}
\caption{Reinforcement learning (RL) learns when and in which direction to perturb by comparing candidate policies in episodes.
(a) The policy $\pi_\theta$. The basis functions $\phi_k$ measure how close the current state $\mathbf x_t$ is to each center $\boldsymbol \mu_k$ (stars). Grey dots are the training states. Two weighted sums of $\phi_k$ give the gate, which decides when to perturb, and the perturbation $\mathbf a_t$. The policy perturbs only when the gate is positive.
(b) At each update, $P$ candidates (dots) are sampled around the current parameters $\theta$ (plus sign). Each candidate runs episodes from the same initial states (open circles). The episodes end after $L$ time steps, but their perturbations also affect the cost after the episodes end. The critic $V_\psi$ is fitted to the episodes and estimates the future cost from any state (darker is higher). It is evaluated at the final states of the episodes (purple dots). The mean cost of each candidate adds the cost during its episodes (orange) and the cost after episodes (striped purple). $\theta$ then moves to a weighted average of the low-cost candidates (filled dots), and the update is repeated until convergence.
}
  \label{fig:rl}
\end{figure}

Before training the policy, we group the training states into clusters, much as cluster analysis groups atmospheric states into weather regimes~\cite{michelangeli1995}. The policy uses the distances from the current state to these centers to decide how to perturb. Because the state variables can have different ranges, each is first standardized by its mean and standard deviation over the training states. 

Figure~\ref{fig:rl} shows the policy $\pi_{\theta}$ and how it is trained schematically. It is a normalized radial basis function (RBF) network~\cite{moody1989} (Figure~\ref{fig:rl}a). It has one hidden layer of $K$ normalized Gaussian units centered on the clusters and a linear output layer.
A given state $\mathbf x_t$ is represented by normalized Gaussian basis-function weights
\begin{equation}
  \phi_k(\mathbf x_t) =
  \frac{\exp\left(-\lVert \tilde{\mathbf x}_t - \boldsymbol \mu_k \rVert^2 / 2h^2\right)}
       {\sum_{k'=1}^{K} \exp\left(-\lVert \tilde{\mathbf x}_t - \boldsymbol \mu_{k'} \rVert^2 / 2h^2\right)},
  \label{eq:basis}
\end{equation}
where $\tilde{\mathbf x}_t$ is the standardized state and $h$ is the width of the basis functions. Here we set $h$ to 1.25 times the average distance from the standardized training states to their nearest centers, similar to~\citeA{schwenker2001}. The basis functions measure how close the state is to each center, and they sum to one.

Like MPC, the RL policy must first decide whether to perturb. MPC makes this decision with forecasts and does not perturb if all stay in the target regime. RL does not run forecasts during control, so its policy makes this decision from the current state with a learned gate. This follows the principle of event-triggered control, with a learned state-dependent gate determining when to apply a perturbation~\cite{baumann2018deep,funk2021learning}. Each cluster has a scalar $g_k$, positive if the policy should perturb near the center and negative if it should not. The gate $g(\mathbf x_t)$ is the average of these numbers, weighted by how close the state is to each center. Each cluster also has a vector $\mathbf w_k$, and the same weighted average of these vectors gives the perturbation $\mathbf a_t$,
\begin{equation}
  g(\mathbf x_t) = \sum_{k=1}^{K} \phi_k(\mathbf x_t)\, g_k,
  \qquad
  \mathbf a_t = \pi_\theta(\mathbf x_t) =
  \begin{cases}
    \sum_{k=1}^{K} \phi_k(\mathbf x_t)\, \mathbf w_k, & g(\mathbf x_t) > 0, \\
    \mathbf 0, & \text{otherwise}.
  \end{cases}
  \label{eq:policy-outputs}
\end{equation}
The policy only perturbs the system when the gate $g(\mathbf x_t)$ is positive. The policy $\pi_\theta$ therefore has parameters $\theta = \{\mathbf w_k, g_k\}_{k=1}^{K}$. Training learns where to perturb through the $g_k$ and how to perturb through the $\mathbf w_k$.

Figure~\ref{fig:rl}b shows how the policy parameters $\theta$ are updated using covariance matrix adaptation evolution strategy (CMA-ES), a derivative-free optimization scheme~\cite{hansen2016,ros2008}. CMA-ES needs neither the gradient of the model, for example from an adjoint, nor the gradient estimates of policy gradient methods~\cite{williams1992,salimans2017}, whose high variance can slow learning~\cite{heidrichmeisner2009}.
At each update, CMA-ES samples $P$ candidates around the current $\theta$.
Each candidate runs $N$ episodes started from the $N$ initial states described above.
Episode $n$ uses the same $\mathbf x_0^{(n)}$ and the same forcing $\boldsymbol\xi^{(n)}$ for all candidates, so the candidates differ only in their policy parameters.

Because each episode ends after $L$ steps and does not include the cost after the episode, a critic function $V_\psi$ estimates the expected discounted sum of these later costs. The critic is another RBF network with its own basis functions $\psi_m$, and its centers and width are found in the same way as those of the policy $\pi_{\theta}$.
It is refitted at every update by least-squares temporal difference (LSTD)~\cite{bradtke1996},
\begin{equation}
  V_\psi(\mathbf x_{\ell-1}) \approx c_\ell + \gamma V_\psi(\mathbf x_\ell),
  \label{eq:critic-fit}
\end{equation}
where $c_\ell$ is the cost at step $\ell$ and $\gamma$ is the discount factor per time step.
The mean cost of candidate $j$ over its $N$ episodes combines the discounted cost during each episode and the discounted critic value of its final state,
\begin{equation}
  \bar J_j = \frac{1}{N} \sum_{n=1}^{N} \left[
    \sum_{\ell=1}^{L} \gamma^{\ell-1} c_{j,\ell}^{(n)}
    + \gamma^{L} V_\psi\left(\mathbf x_{j,L}^{(n)}\right)
  \right],
  \label{eq:rl-cost}
\end{equation}
where $c_{j,\ell}^{(n)}$ is the cost of candidate $j$ at time step $\ell$ of episode $n$, and $\mathbf x_{j,L}^{(n)}$ is the final state of that episode.
CMA-ES then updates $\theta$ with a weighted average of the candidates with the lowest mean costs. After $\tau$ updates, the final policy $\pi_\theta$ is used for control. 
At each update, the $P$ candidates and the current policy each run $N$ episodes of $L$ steps, so training requires $\tau(P+1)NL$ model steps in total.
Parameters used to train the policies for the two models are listed in Table~\ref{tab:settings-rl}.

\begin{table}[H]
\caption{RL Settings for Lorenz--63 and Holton--Mass}
\label{tab:settings-rl}
\centering
\begin{tabular}{l c c}
\hline
Setting & Lorenz--63 & Holton--Mass \\
\hline
Training states & 5,000 & 5,000 \\
Policy clusters $K$ & 20 & 10 \\
Critic clusters & 100 & 50 \\
Discount factor $\gamma$ & 0.99 & 0.95 \\
Candidate policies $P$ & 16 & 16 \\
Episodes $N$ per update & 20 & 30 \\
Episode length $L$ (model steps) & 100 & 3,000 \\
Updates $\tau$ & 75 & 40 \\
\hline
\end{tabular}
\end{table}

\subsection{Experimental Setup}
\label{sec:experiments}

For Lorenz--63, we run the system without noise for 15,000 model steps (150 time units). The first 5,000 model steps (50 time units) are the training period, and the remaining 10,000 (100 time units) are the test period. For Holton--Mass, we run the system with one realization of the stochastic forcing for 1,500,000 model steps (15,000 days). The first 5,000 days are the training period, and the remaining 10,000 days are the test period. The training period provides the training states to run episodes used to optimize the RL policy (Section~\ref{sec:rl}). MPC needs no training.
At each step, the controller decides whether to perturb the system and, if so, how. One control interval is one model step in Lorenz--63 and one day (100 model steps) in Holton--Mass.
Each test period therefore requires 10,000 control decisions.
We evaluate each controller by the number of \textit{exits} and the fraction of time spent outside the target regime. An exit is counted each time the regime variable leaves the target regime. We also compare the number of model steps each method uses to prevent regime transitions. The model steps used by each method are described in Sections~\ref{sec:mpc} and~\ref{sec:rl}. A good control algorithm keeps the number of exits and the fraction of time spent outside the target regime small while using as few model steps as possible.

\section{Results}
\label{sec:results}

\subsection{MPC and RL Keep Lorenz--63 in the Positive Lobe}
\label{sec:lorenz-63}

\begin{figure}[!htbp]
  \centering
  \includegraphics[width=\textwidth]{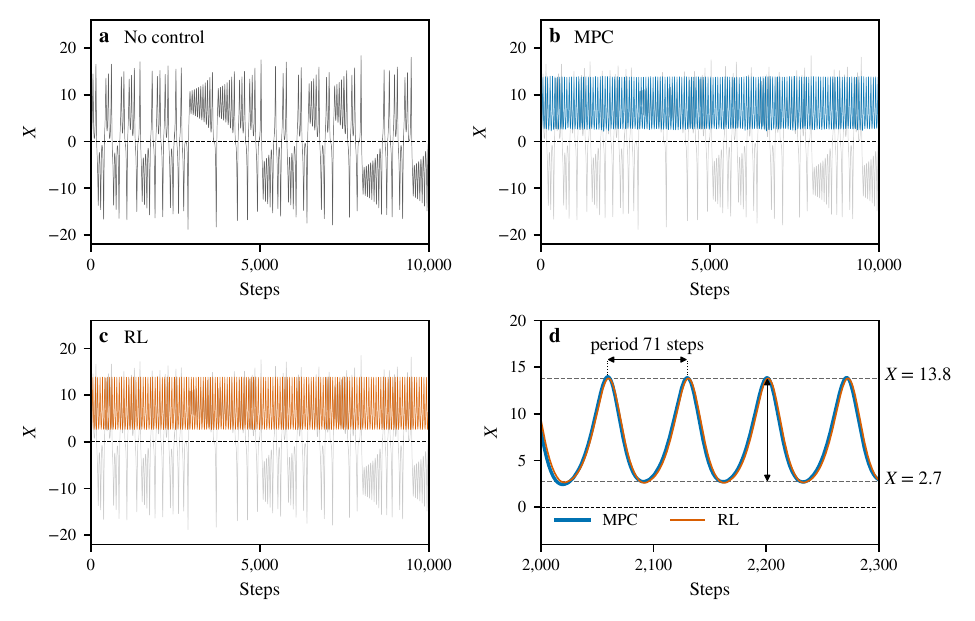}
    \caption{MPC and RL keep Lorenz--63 in the target regime, ${X > 0}$, over the whole test period.
    (a) Without control $X$ switches between the two lobes and is below 0 for 46\% of the test period.
    (b, c) In the test period, model predictive control (MPC, blue) and reinforcement learning (RL, orange) add a small perturbation to the state when needed, and $X$ stays above 0 (control is successful for both methods).
    The light grey line is the run without control. 
    (d) Both controlled runs follow the same loop, as seen on this small section of the test period (steps 2,000--2,300).}
  \label{fig:l63_control}
\end{figure}

Figure~\ref{fig:l63_control} shows that both MPC and RL keep the Lorenz--63 system in the target regime ($X > 0$) throughout the test period.
Without control, $X$ switches frequently between the two regimes, $X < 0$ and $X > 0$ (Figure~\ref{fig:l63_control}a). During the test period, it leaves the target regime 27 times and is outside it for 46\% of the time.
Figure~\ref{fig:l63_control}b shows the run controlled by MPC, which uses $M = 10$ forecasts of $H = 100$ time steps each.
$X$ stays above 0 throughout the test period when controlled by MPC. Over the 10,000 steps of control, MPC uses 2.3 $\times 10^8$ model steps to forecast and optimize perturbations.
Figure~\ref{fig:l63_control}c shows the run controlled by RL. RL is as effective at controlling the model as MPC.
Training consists of 75 updates, and each update runs 16 new candidate policies and the current policy on 20 episodes of 100 time steps. In total, training uses $2.6 \times 10^{6}$ model steps.
Figure~\ref{fig:l63_control}d shows that the MPC and RL controlled trajectories are similar, and possibly near a UPO~\cite{ott1990}. 

\subsection{MPC and RL Prevent Transitions to the Weak Vortex}
\label{sec:holton-mass}

\begin{figure}[!htbp]
  \centering
  \includegraphics[width=\textwidth]{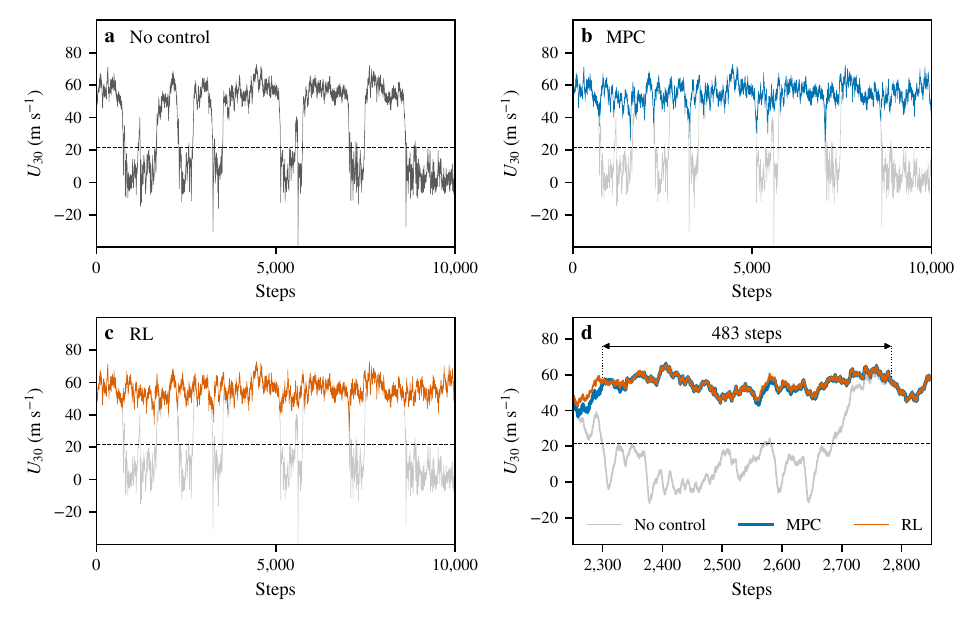}
  \caption{MPC and RL keep Holton--Mass in the target regime, ${U_{30} > 21.4}$~m~s$^{-1}$, over the whole test period.
    (a) Without control, $U_{30}$ switches between the strong and the weak vortex and is below 21.4~m~s$^{-1}$ for 38\% of the 10,000 steps of the test period.
    (b, c) Both model predictive control (MPC, blue) and reinforcement learning (RL, orange) prevent transitions and keep $U_{30}$ above 21.4~m~s$^{-1}$.
    The light grey line is the run without control. The black dashed line marks ${U_{30} = 21.4}$~m~s$^{-1}$.
    (d) At step 2,300, $U_{30}$ falls to the weak vortex without control, whereas both controlled runs stay in the strong vortex and rejoin the uncontrolled run after 483 steps.}
  \label{fig:hm_control}
\end{figure}

Figure~\ref{fig:hm_control} shows that both MPC and RL keep the Holton--Mass system in the target regime ($U_{30} > 21.4$~m~s$^{-1}$) throughout the test period.
Without control, the system switches between the strong-vortex and weak-vortex regimes (Figure~\ref{fig:hm_control}a). During the test period, daily values of $U_{30}$ leave the target regime 26 times and are below 21.4~m~s$^{-1}$ for 38\% of the time.
Figure~\ref{fig:hm_control}b shows the run controlled by MPC, which uses ${M = 10}$ forecasts of ${H = 15}$ days each.
$U_{30}$ stays above 21.4~m~s$^{-1}$ throughout the test period. Over the 10{,}000 days of control, MPC uses $3.6 \times 10^{8}$ model steps to forecast and optimize.
Figure~\ref{fig:hm_control}c shows the run controlled by RL. $U_{30}$ also stays in the target regime, but RL uses the model only before control, to train the policy.
Training consists of 40 updates, and each update runs 16 new candidate policies and the current policy on 30 episodes of 30 days (3,000 steps). In total, training uses $6.1 \times 10^{7}$ model steps.
Figure~\ref{fig:hm_control}d shows an event in which the run without control enters the weak-vortex regime, but both controlled runs stay in the strong-vortex regime. Without control, $U_{30}$ falls to $-11.9$~m~s$^{-1}$, whereas it stays above 30~m~s$^{-1}$ in both controlled trajectories. The MPC and RL controlled trajectories are similar, but not as similar as they were for the Lorenz--63 model. Both controlled runs follow their own path in the strong vortex and rejoin the run without control 483 steps after the fall, about 100 steps after it returns to the strong vortex.

\subsection{RL Matches Long-Horizon MPC with Fewer Model Steps}

\begin{figure}[!htbp]
  \centering
  \includegraphics[width=\textwidth]{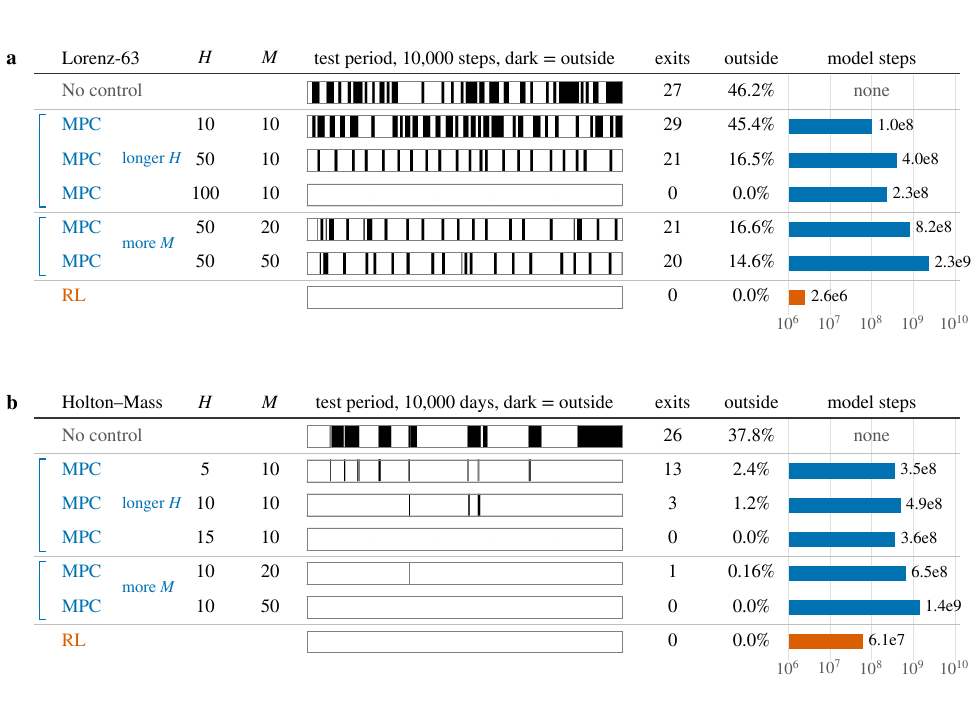}
\caption{
MPC prevents transitions only with a long enough forecast horizon, and at every horizon it uses more model steps during the test than RL uses for training.
(a) Lorenz--63 and (b) Holton--Mass. 
Each row is one control setting over the test period, without control, with model predictive control (MPC, blue) at longer horizons $H$ or more forecasts $M$, and with reinforcement learning (RL, orange).
The strip is dark where the system is outside the target regime. 
The columns give the number of exits, the percentage of time outside the target regime, and the model steps used by MPC during the test and by RL for training.
}
  \label{fig:mpc_horizon}
\end{figure}

MPC fails to prevent regime transitions, counted as exits from the target regime, when its forecast horizon is too short (Figure~\ref{fig:mpc_horizon}).
In Lorenz--63, a shorter horizon does not always reduce the cost: MPC uses $4.0 \times 10^{8}$ model steps at $H = 50$, compared with $2.3 \times 10^{8}$ at $H = 100$.
This is because optimization is harder for a shorter horizon, and MPC optimizes at 55\% of control steps at $H = 50$, compared with 46\% at $H = 100$.
In Holton--Mass, extending the horizon from 5 to 15 days reduces the number of exits from 13 to zero, but all tested horizons require more than $10^8$ model steps.
By comparison, RL prevents all exits after training with $2.6 \times 10^{6}$ model steps in Lorenz--63 and $6.1 \times 10^{7}$ in Holton--Mass.
More forecasts at each step substantially improve control in Holton--Mass but offer little benefit in Lorenz--63. Increasing $M$ from 10 to 20 and 50 reduces the exits at $H = 10$ days from 3 to 1 and 0, but the model steps rise to $6.5 \times 10^{8}$ and $1.4 \times 10^{9}$. In Lorenz--63 at $H = 50$, MPC still has 21 and 20 exits with $8.2 \times 10^{8}$ and $2.3 \times 10^{9}$ model steps.

\subsection{RL Performance Improves with More Training but Fluctuates}
\begin{figure}[!htbp]
  \centering
  \includegraphics[width=\textwidth]{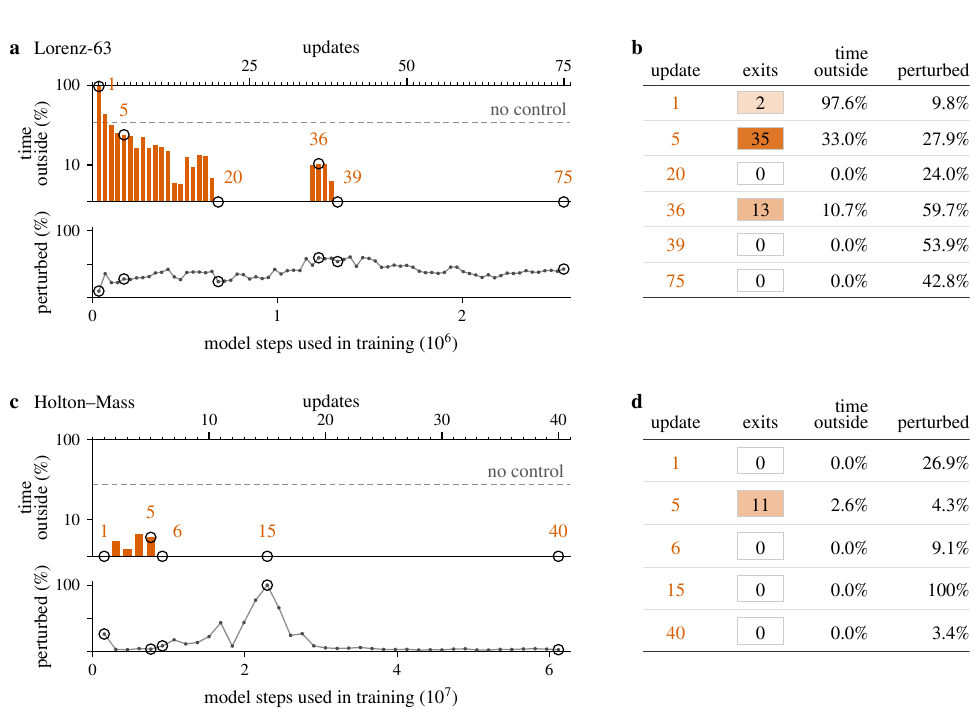}
\caption{
RL learning in Lorenz--63 (a, b) and Holton--Mass (c, d).
RL keeps both models in the target regime before training ends.
(a, c) Each bar is the policy after one update, against the model steps used for training until then (bottom) and the number of updates (top). 
The upper track gives the time outside, the percentage of test time steps outside the target regime. 
The dashed line gives it without control. The lower track gives the percentage of steps with a perturbation. Black rings mark the policies in the tables, named by their update. (b, d) Exits, time outside and perturbed steps of these policies in the test.
}
\label{fig:rl_learning}
\end{figure}

RL test performance generally improves with more training, with some fluctuation (Figure~\ref{fig:rl_learning}).
In Lorenz--63, the fraction of test time outside the target regime first reaches zero after 20 updates, with $6.8 \times 10^{5}$ model steps of training. It briefly increases at updates 35 to 38, with 4 to 13 exits, and stays zero from update 39 ($1.33 \times 10^{6}$ model steps) onward.
In Holton--Mass, the policy after the first update already prevents all exits, but it perturbs on 26.9\% of days (Figure~\ref{fig:rl_learning}c, d).
The policy then tries to reduce the perturbation rate to around 4\% in the next four updates, but this lets the trajectory leave the target regime, with 11 exits after update 5 ($7.7 \times 10^{6}$ model steps).
From update 6 ($9.2 \times 10^{6}$ model steps) onward, every policy keeps the system in the target regime. Perturbation frequency first increases after exits disappear, and the policy perturbs every day at update 15. The perturbation frequency then gradually decreases until the end of training, reaching 3.4\% for the final policy. To test whether the result depends on one training run, we repeated RL training 20 times in each model with different random seeds. Every trained policy kept the system in the target regime during the test period.

\subsection{RL Controls Faster Than MPC Once Trained}
\label{sec:computation}

Once trained, RL controls both models much faster than MPC, and its speed-up grows from Lorenz--63 to Holton--Mass. We measure wall-clock times on one thread of an Apple M4 processor. All times include running the model. One model step of Holton--Mass takes about 37 times longer than one model step of Lorenz--63. Holton--Mass has 75 variables and Lorenz--63 has 3 variables. In the main control runs, RL is about 80 times faster than MPC per step in Lorenz--63 and about 760 times faster per day in Holton--Mass.

\begin{figure}[!htbp]
\centering
\includegraphics[width=\textwidth]{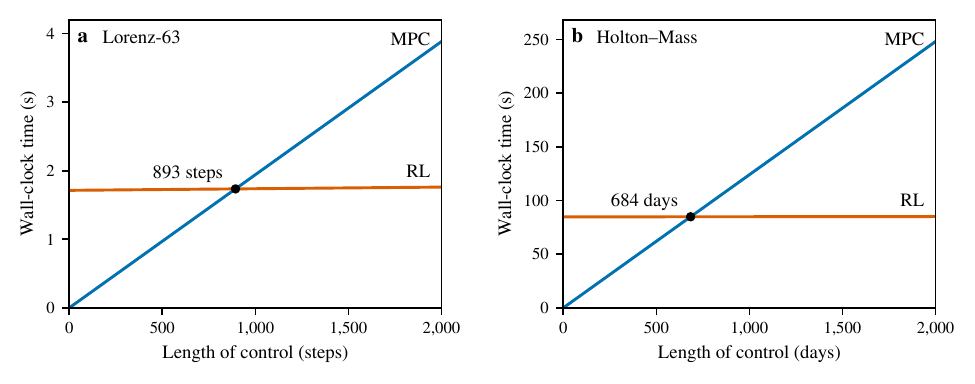}
\caption{After training once, RL takes less computing time than MPC when the control test lasts longer than 893 steps in Lorenz--63 and 684 days in Holton--Mass.
Wall-clock time on one processor thread against the length of control, for (a) Lorenz--63 and (b) Holton--Mass.
The lines are drawn with these values, and the dots mark where they cross.}
\label{fig:wall_time}
\end{figure}

RL needs training before it can control, and MPC does not. Training takes 1.7~s in Lorenz--63 and 1.4~min in Holton--Mass. Figure~\ref{fig:wall_time} adds this training time to the time of control. RL takes less total time than MPC when control lasts longer than 893 steps in Lorenz--63 (Figure~\ref{fig:wall_time}a) and 684 days in Holton--Mass (Figure~\ref{fig:wall_time}b). Both lengths are shorter than our tests of 10,000 steps and 10,000 days. From Lorenz--63 to Holton--Mass, the time of MPC per time step grows by about 64 times, and the time of RL grows by only about 7 times. MPC therefore slows down much more than RL as the model becomes more complex. These times show that both controllers are fast for these idealized models, and that the advantage of RL grows for more computationally intensive models and longer control times.

\section{Discussion}
\label{sec:discussion}

RL shifts the cost of forecasting and optimization from each control decision to training. Once a policy has learned to control well, each control decision is about $80$ times faster than with MPC in Lorenz--63 and $760$ times faster in the Holton--Mass model (Section~\ref{sec:computation}). Our experiments show that, with enough training, the policy can be reused: in each model, it controls well for all 10{,}000 control decisions in the test period. The speedup is larger in the Holton--Mass model because, for each decision, RL only evaluates the policy network, whereas MPC runs model forecasts to optimize the actions. In more complex models, these forecasts will be slower, so the speed advantage of RL during control may be even larger. For weather control, a learned policy could choose an action as soon as an estimate of the current state is available, without first running a new forecast. This might make the difference between a control strategy being practically feasible or not. Moreover, the RL learning process might involve the atmosphere itself, instead of just a model of it.

For both MPC and RL the cost of controlling a high-dimensional weather model could make the task impossible: MPC runs forecasts at each control decision, whereas on-policy RL needs many model runs to generate training episodes~\cite{haarnoja2018,nath2026,ota2020dimensionality,zhang2025intervene}. 
The two atmospheric models considered here contain just 3 and 75 state variables, far fewer than are needed to represent global atmospheric fields in realistic weather applications. 
Possible RL approaches to address this computation and data challenge include reusing past experience~\cite{mnih2015} and learning from previously collected data~\cite{fujimoto2019,levine2020offline}. 

Future work should also consider atmospheric systems whose dynamics are not fully known. 
MPC always requires a forecast model, either physics-based or learned from data, and errors in that model can affect its decisions~\cite{hewing2020}. 
MPC may therefore control less effectively or less efficiently than it does in this work, where the dynamics are perfectly known and specified. 
Model-free RL offers a promising option for systems whose dynamics are only partially known because it can learn directly from data, without an explicit forecast model~\cite{bucci2019,ikemoto2019}.

\section{Conclusion}
\label{sec:conclusion}

In this study, we showed that reinforcement learning (RL) can control (prevent regime transitions) the low-order chaotic atmospheric models Lorenz--63 and Holton--Mass as effectively as model predictive control (MPC). Unless the control sequence is short, RL is more computationally efficient than MPC, especially for the somewhat more computationally intensive Holton--Mass model. This suggests RL may scale well to operational weather scenarios in which an accurate model is extremely computationally expensive.

\section*{Code Availability}

This study uses no new data. The code used in this study is available at \url{https://github.com/plyu3/weather-control}. 

\section*{AI Usage}

During the preparation of this work, we used Claude Opus 5.5 to develop code, create figures and tables, and improve manuscript readability. We reviewed, tested, and substantially revised all AI-assisted outputs and take full responsibility for the content of the published article.

\section*{Conflict of Interest Disclosure}

The authors declare there are no conflicts of interest for this manuscript.

\section*{Acknowledgments}
This work was funded in part by the United States National Science Foundation through award NSF RISE--2425898. NC was supported by a Summer Polsky Research Fellowship Award from the Institute for Climate and Sustainable Growth at the University of Chicago.

\bibliographystyle{unsrtnat}
\bibliography{references}

@article{willoughby1985,
  author  = {Willoughby, Hugh E. and Jorgensen, David P. and Black, Robert A.
             and Rosenthal, Stanley L.},
  title   = {Project {STORMFURY}: A scientific chronicle 1962--1983},
  journal = {Bulletin of the American Meteorological Society},
  year    = {1985},
  volume  = {66},
  number  = {5},
  pages   = {505--514},
  doi     = {10.1175/1520-0477(1985)066<0505:PSASC>2.0.CO;2}
}

@article{hoffman2002,
  author  = {Hoffman, Ross N.},
  title   = {Controlling the Global Weather},
  journal = {Bulletin of the American Meteorological Society},
  year    = {2002},
  volume  = {83},
  pages   = {241--248},
  doi     = {10.1175/1520-0477(2002)083<0241:CTGW>2.3.CO;2}
}

@article{lorenz1963,
  author  = {Lorenz, Edward N.},
  title   = {Deterministic Nonperiodic Flow},
  journal = {Journal of the Atmospheric Sciences},
  year    = {1963},
  volume  = {20},
  pages   = {130--141},
  doi     = {10.1175/1520-0469(1963)020<0130:DNF>2.0.CO;2}
}

@article{lorenz1969,
  author  = {Lorenz, Edward N.},
  title   = {The Predictability of a Flow Which Possesses Many Scales of Motion},
  journal = {Tellus},
  year    = {1969},
  volume  = {21},
  number  = {3},
  pages   = {289--307},
  doi     = {10.1111/j.2153-3490.1969.tb00444.x}
}

@article{ott1990,
  author  = {Ott, Edward and Grebogi, Celso and Yorke, James A.},
  title   = {Controlling Chaos},
  journal = {Physical Review Letters},
  year    = {1990},
  volume  = {64},
  number  = {11},
  pages   = {1196--1199},
  doi     = {10.1103/PhysRevLett.64.1196}
}

@article{tziperman1997controlling,
  title={Controlling spatiotemporal chaos in a realistic {El Nino} prediction model},
  author={Tziperman, Eli and Scher, Harvey and Zebiak, Stephen E and Cane, Mark A},
  journal={Physical Review Letters},
  volume={79},
  number={6},
  pages={1034},
  year={1997},
  publisher={APS}
}

@article{zebiak1987model,
  title={A model {El Ni\~n}o--southern oscillation},
  author={Zebiak, Stephen E and Cane, Mark A},
  journal={Monthly Weather Review},
  volume={115},
  number={10},
  pages={2262--2278},
  year={1987}
}

@article{hoffman2006,
  author  = {Hoffman, Ross N. and Henderson, John M. and Leidner, S. Mark and Grassotti, Christopher and Nehrkorn, Thomas},
  title   = {The Response of Damaging Winds of a Simulated Tropical Cyclone to Finite-Amplitude Perturbations of Different Variables},
  journal = {Journal of the Atmospheric Sciences},
  year    = {2006},
  volume  = {63},
  number  = {7},
  pages   = {1924--1937},
  doi     = {10.1175/JAS3720.1}
}

@article{plotkin2019,
  author  = {Plotkin, David A. and Webber, Robert J. and O'Neill, Morgan E. and Weare, Jonathan and Abbot, Dorian S.},
  title   = {Maximizing Simulated Tropical Cyclone Intensity with Action Minimization},
  journal = {Journal of Advances in Modeling Earth Systems},
  year    = {2019},
  volume  = {11},
  pages   = {863--891},
  doi     = {10.1029/2018MS001419}
}

@article{mayne2000,
  author  = {Mayne, David Q. and Rawlings, James B. and Rao, Christopher V. and Scokaert, Pierre O. M.},
  title   = {Constrained Model Predictive Control: Stability and Optimality},
  journal = {Automatica},
  year    = {2000},
  volume  = {36},
  number  = {6},
  pages   = {789--814},
  doi     = {10.1016/S0005-1098(99)00214-9}
}

@book{rawlings2017,
  author    = {Rawlings, James B. and Mayne, David Q. and Diehl, Moritz M.},
  title     = {Model Predictive Control: Theory, Computation, and Design},
  publisher = {Nob Hill Publishing},
  address   = {Madison, Wisconsin},
  year      = {2017},
  edition   = {2nd},
  isbn      = {978-0-9759377-3-0}
}

@book{suttonbarto2018,
  author    = {Sutton, Richard S. and Barto, Andrew G.},
  title     = {Reinforcement Learning: An Introduction},
  publisher = {MIT Press},
  address   = {Cambridge, Massachusetts},
  year      = {2018},
  edition   = {2nd},
  isbn      = {978-0-262-03924-6}
}

@inproceedings{hamrick2021,
  author    = {Hamrick, Jessica B. and Friesen, Abram L. and Behbahani, Feryal and Guez, Arthur and Viola, Fabio and Witherspoon, Sims and Anthony, Thomas and Buesing, Lars and Veli{\v{c}}kovi{\'c}, Petar and Weber, Th{\'e}ophane},
  title     = {On the role of planning in model-based deep reinforcement learning},
  booktitle = {International Conference on Learning Representations},
  year      = {2021},
  url       = {https://arxiv.org/abs/2011.04021}
}

@article{richalet1978,
  author  = {Richalet, Jacques and Rault, Andr\'{e} and Testud, Jean L. and Papon, Jean},
  title   = {Model Predictive Heuristic Control: Applications to Industrial Processes},
  journal = {Automatica},
  year    = {1978},
  volume  = {14},
  number  = {5},
  pages   = {413--428},
  doi     = {10.1016/0005-1098(78)90001-8}
}

@article{garcia1989,
  author  = {Garc\'{i}a, Carlos E. and Prett, David M. and Morari, Manfred},
  title   = {Model Predictive Control: Theory and Practice---A Survey},
  journal = {Automatica},
  year    = {1989},
  volume  = {25},
  number  = {3},
  pages   = {335--348},
  doi     = {10.1016/0005-1098(89)90002-2}
}

@article{qin2003,
  author  = {Qin, S. Joe and Badgwell, Thomas A.},
  title   = {A survey of industrial model predictive control technology},
  journal = {Control Engineering Practice},
  year    = {2003},
  volume  = {11},
  number  = {7},
  pages   = {733--764},
  doi     = {10.1016/S0967-0661(02)00186-7}
}

@article{miyoshi2022,
  author  = {Miyoshi, Takemasa and Sun, Qiwen},
  title   = {Control Simulation Experiment with {Lorenz}'s Butterfly Attractor},
  journal = {Nonlinear Processes in Geophysics},
  year    = {2022},
  volume  = {29},
  pages   = {133--139},
  doi     = {10.5194/npg-29-133-2022}
}

@article{kawasaki2024,
  author  = {Kawasaki, Fumitoshi and Kotsuki, Shunji},
  title   = {Leading the {Lorenz 63} System toward the Prescribed Regime by Model Predictive Control Coupled with Data Assimilation},
  journal = {Nonlinear Processes in Geophysics},
  year    = {2024},
  volume  = {31},
  pages   = {319--333},
  doi     = {10.5194/npg-31-319-2024}
}

@article{kurosawa2025,
  author  = {Kurosawa, Kenta and Okazaki, Atsushi and Kawasaki, Fumitoshi and Kotsuki, Shunji},
  title   = {Ensemble-Based Model Predictive Control Using Data Assimilation Techniques},
  journal = {Nonlinear Processes in Geophysics},
  year    = {2025},
  volume  = {32},
  pages   = {293--307},
  doi     = {10.5194/npg-32-293-2025}
}

@article{higuchi2025,
  author  = {Higuchi, Yuta and Nagai, Rikuto and Okazaki, Atsushi and Ogura, Masaki and Wakamiya, Naoki},
  title   = {Comparative Analysis of Black-Box Optimization Methods for Weather Intervention Design},
  journal = {arXiv [preprint]},
  year    = {2025},
  doi     = {10.48550/arXiv.2505.10843}
}

@article{qiu2026,
  author  = {Qiu, Binquan and Ren, Qiuyi and Higuchi, Yuta and He, Houtian and Yasunaga, Kazuaki and Bai, Yang and Ogura, Masaki},
  title   = {Physics-Informed Sampling-Based Model Predictive Control for Event-Scale Precipitation Regulation},
  journal = {EGUsphere [preprint]},
  year    = {2026},
  doi     = {10.5194/egusphere-2026-5677}
}

@article{sawada2026,
  author  = {Sawada, Yohei and Minamide, Masashi and Yan, Yuyue and Hashimoto, Kazumune and Duc, Le},
  title   = {Data-Driven Exploration of Tropical Cyclone's Controllability},
  journal = {Geophysical Research Letters},
  year    = {2026},
  pages   = {e2025GL120393},
  doi     = {10.1029/2025GL120393}
}

@article{huang2026,
  author  = {Huang, Qin and Liu, Moyan and Kwon, Yeongbin and Lall, Upmanu},
  title   = {Steering Tropical Cyclones Using Small Perturbations in an {AI} Weather Model},
  journal = {arXiv [preprint]},
  year    = {2026},
  doi     = {10.48550/arXiv.2605.29248}
}

@article{ueyama2026,
  author  = {Ueyama, Ayumu and Kawamoto, Kazuhiko and Kera, Hiroshi},
  title   = {Guided Diffusion Sampling for Precipitation Forecast Interventions},
  journal = {arXiv [preprint]},
  year    = {2026},
  doi     = {10.48550/arXiv.2605.14317}
}

@article{bellman1957mdp,
  author  = {Bellman, Richard},
  title   = {A {Markovian} Decision Process},
  journal = {Journal of Mathematics and Mechanics},
  year    = {1957},
  volume  = {6},
  number  = {5},
  pages   = {679--684}
}

@incollection{michie1968,
  author    = {Michie, D. and Chambers, R. A.},
  title     = {{BOXES}: An Experiment in Adaptive Control},
  booktitle = {Machine Intelligence 2},
  editor    = {Dale, E. and Michie, D.},
  publisher = {Oliver and Boyd},
  address   = {Edinburgh},
  year      = {1968},
  pages     = {137--152}
}

@article{rabault2019,
  author  = {Rabault, Jean and Kuchta, Miroslav and Jensen, Atle and R{\'e}glade, Ulysse and Cerardi, Nicolas},
  title   = {Artificial Neural Networks Trained through Deep Reinforcement Learning Discover Control Strategies for Active Flow Control},
  journal = {Journal of Fluid Mechanics},
  year    = {2019},
  volume  = {865},
  pages   = {281--302},
  doi     = {10.1017/jfm.2019.62}
}

@article{beintema2020,
  author  = {Beintema, Gerben and Corbetta, Alessandro and Biferale, Luca and Toschi, Federico},
  title   = {Controlling {Rayleigh--B{\'e}nard} convection via reinforcement learning},
  journal = {Journal of Turbulence},
  volume  = {21},
  number  = {9--10},
  pages   = {585--605},
  year    = {2020},
  doi     = {10.1080/14685248.2020.1797059}
}

@article{fan2020,
  author  = {Fan, Dixia and Yang, Liu and Wang, Zhicheng and Triantafyllou, Michael S. and Karniadakis, George Em},
  title   = {Reinforcement learning for bluff body active flow control in experiments and simulations},
  journal = {Proceedings of the National Academy of Sciences},
  volume  = {117},
  number  = {42},
  pages   = {26091--26098},
  year    = {2020},
  doi     = {10.1073/pnas.2004939117}
}

@article{vignon2023,
  author  = {Vignon, Colin and Rabault, Jean and Vasanth, Joel and Alc{\'a}ntara-{\'A}vila, Francisco and Mortensen, Mikael and Vinuesa, Ricardo},
  title   = {Effective control of two-dimensional {Rayleigh--B{\'e}nard} convection: Invariant multi-agent reinforcement learning is all you need},
  journal = {Physics of Fluids},
  volume  = {35},
  number  = {6},
  pages   = {065146},
  year    = {2023},
  doi     = {10.1063/5.0153181}
}

@article{degrave2022,
  author = {Degrave, Jonas and Felici, Federico and Buchli, Jonas and Neunert, Michael and Tracey, Brendan and Carpanese, Francesco and Ewalds, Timo and Hafner, Roland and Abdolmaleki, Abbas and de las Casas, Diego and Donner, Craig and Fritz, Leslie and Galperti, Cristian and Huber, Andrea and Keeling, James and Tsimpoukelli, Maria and Kay, Jackie and Merle, Antoine and Moret, Jean-Marc and Noury, Seb and Pesamosca, Federico and Pfau, David and Sauter, Olivier and Sommariva, Cristian and Coda, Stefano and Duval, Basil and Fasoli, Ambrogio and Kohli, Pushmeet and Kavukcuoglu, Koray and Hassabis, Demis and Riedmiller, Martin},
  title = {Magnetic control of tokamak plasmas through deep reinforcement learning},
  journal = {Nature},
  volume = {602},
  pages = {414--419},
  year = {2022},
  doi = {10.1038/s41586-021-04301-9}
}

@article{seo2024,
  author  = {Seo, Jaemin and Kim, SangKyeun and Jalalvand, Azarakhsh and Conlin, Rory and Rothstein, Andrew and Abbate, Joseph and Erickson, Keith and Wai, Josiah and Shousha, Ricardo and Kolemen, Egemen},
  title   = {Avoiding fusion plasma tearing instability with deep reinforcement learning},
  journal = {Nature},
  volume  = {626},
  number  = {8000},
  pages   = {746--751},
  year    = {2024},
  doi     = {10.1038/s41586-024-07024-9}
}

@article{bellemare2020,
  author  = {Bellemare, Marc G. and Candido, Salvatore and Castro, Pablo Samuel and Gong, Jun and Machado, Marlos C. and Moitra, Subhodeep and Ponda, Sameera S. and Wang, Ziyu},
  title   = {Autonomous navigation of stratospheric balloons using reinforcement learning},
  journal = {Nature},
  volume  = {588},
  number  = {7836},
  pages   = {77--82},
  year    = {2020},
  doi     = {10.1038/s41586-020-2939-8}
}

@article{vashishtha2020,
  author  = {Vashishtha, Sumit and Verma, Siddhartha},
  title   = {Restoring chaos using deep reinforcement learning},
  journal = {Chaos: An Interdisciplinary Journal of Nonlinear Science},
  year    = {2020},
  volume  = {30},
  number  = {3},
  pages   = {031102},
  doi     = {10.1063/5.0002047}
}

@article{yau2024ppo,
  author  = {Yau, Her-Terng and Kuo, Ping-Huan and Luan, Po-Chien and Tseng, Yung-Ruen},
  title   = {Proximal Policy Optimization-Based Controller for Chaotic Systems},
  journal = {International Journal of Robust and Nonlinear Control},
  year    = {2024},
  volume  = {34},
  number  = {1},
  pages   = {586--601},
  doi     = {10.1002/rnc.6988}
}

@misc{bucci2019,
  author        = {Bucci, Michele Alessandro and Semeraro, Onofrio and Allauzen, Alexandre and Wisniewski, Guillaume and Cordier, Laurent and Mathelin, Lionel},
  title         = {Control of chaotic systems by Deep Reinforcement Learning},
  year          = {2019},
  eprint        = {1906.07672},
  archivePrefix = {arXiv},
  doi           = {10.48550/arXiv.1906.07672}
}

@article{zeng2021,
  author  = {Zeng, Kevin and Graham, Michael D.},
  title   = {Symmetry reduction for deep reinforcement learning active control of chaotic spatiotemporal dynamics},
  journal = {Physical Review E},
  volume  = {104},
  number  = {1},
  pages   = {014210},
  year    = {2021},
  doi     = {10.1103/PhysRevE.104.014210}
}

@article{dewitt2019,
  author  = {de Witt, Christian Schroeder and Hornigold, Thomas},
  title   = {Stratospheric Aerosol Injection as a Deep Reinforcement Learning Problem},
  journal = {arXiv preprint},
  year    = {2019},
  eprint  = {1905.07366},
  archivePrefix = {arXiv},
  url     = {https://arxiv.org/abs/1905.07366},
}

@article{quan2025,
  author  = {Quan, Heng and Koll, Daniel and Lutsko, Nicholas and
             Yuval, Janni},
  title   = {Solar Geoengineering Strategies Based on Reinforcement Learning},
  journal = {Journal of Geophysical Research: Atmospheres},
  year    = {2025},
  doi     = {10.1029/2025JD044319},
}

@article{holtonmass1976,
  author  = {Holton, James R. and Mass, Clifford},
  title   = {Stratospheric Vacillation Cycles},
  journal = {Journal of the Atmospheric Sciences},
  year    = {1976},
  volume  = {33},
  number  = {11},
  pages   = {2218--2225},
  doi     = {10.1175/1520-0469(1976)033<2218:SVC>2.0.CO;2}
}

@article{saltzman1962,
  author  = {Saltzman, Barry},
  title   = {Finite Amplitude Free Convection as an Initial Value Problem---{I}},
  journal = {Journal of the Atmospheric Sciences},
  year    = {1962},
  volume  = {19},
  number  = {4},
  pages   = {329--341},
  doi     = {10.1175/1520-0469(1962)019<0329:FACAAI>2.0.CO;2}
}

@article{yoden1987a,
  author  = {Yoden, Shigeo},
  title   = {Bifurcation Properties of a Stratospheric Vacillation Model},
  journal = {Journal of the Atmospheric Sciences},
  year    = {1987},
  volume  = {44},
  number  = {13},
  pages   = {1723--1733},
  doi     = {10.1175/1520-0469(1987)044<1723:BPOASV>2.0.CO;2}
}

@article{sjoberg2014,
  author  = {Sjoberg, Jeremiah P. and Birner, Thomas},
  title   = {Stratospheric Wave--Mean Flow Feedbacks and Sudden Stratospheric Warmings in a Simple Model Forced by Upward Wave Activity Flux},
  journal = {Journal of the Atmospheric Sciences},
  year    = {2014},
  volume  = {71},
  number  = {11},
  pages   = {4055--4071},
  doi     = {10.1175/JAS-D-14-0113.1}
}

@article{birner2008,
  author  = {Birner, Thomas and Williams, Paul D.},
  title   = {Sudden Stratospheric Warmings as Noise-Induced Transitions},
  journal = {Journal of the Atmospheric Sciences},
  year    = {2008},
  volume  = {65},
  number  = {10},
  pages   = {3337--3343},
  doi     = {10.1175/2008JAS2770.1}
}

@article{finkel2021,
  author  = {Finkel, Justin and Webber, Robert J. and Gerber, Edwin P. and Abbot, Dorian S. and Weare, Jonathan},
  title   = {Learning Forecasts of Rare Stratospheric Transitions from Short Simulations},
  journal = {Monthly Weather Review},
  year    = {2021},
  volume  = {149},
  number  = {11},
  pages   = {3647--3669},
  doi     = {10.1175/MWR-D-21-0024.1}
}

@article{boscu2026ai,
  author  = {Boscu, C. Daniel and
             Hernandez, Daniel and
             Ventura, Fabio Alvarez and
             Finkel, Justin and
             Chattopadhyay, Ashesh and
             Hassanzadeh, Pedram and
             Abbot, Dorian S.},
  title   = {{AI} Emulation of Stochastic Sudden Stratospheric
             Warming With Interpretable Latent Structure},
  journal = {Journal of Geophysical Research: Machine Learning and Computation},
  year    = {2026},
  volume  = {3},
  number  = {5},
  pages   = {e2026JH001387},
  doi     = {10.1029/2026JH001387},
  url     = {https://doi.org/10.1029/2026JH001387}
}

@inproceedings{kapernick2014,
  author    = {K{\"a}pernick, Bartosz and Graichen, Knut},
  title     = {The gradient based nonlinear model predictive control software {GRAMPC}},
  booktitle = {2014 European Control Conference (ECC)},
  year      = {2014},
  pages     = {1170--1175},
  address   = {Strasbourg, France},
  publisher = {IEEE},
  doi       = {10.1109/ECC.2014.6862353}
}

@article{englert2019,
  author  = {Englert, Tobias and V{\"o}lz, Andreas and Mesmer, Felix and Rhein, S{\"o}nke and Graichen, Knut},
  title   = {A software framework for embedded nonlinear model predictive control using a gradient-based augmented {L}agrangian approach ({GRAMPC})},
  journal = {Optimization and Engineering},
  year    = {2019},
  volume  = {20},
  number  = {3},
  pages   = {769--809},
  doi     = {10.1007/s11081-018-9417-2}
}

@inproceedings{bharadhwaj2020,
  author    = {Bharadhwaj, Homanga and Xie, Kevin and Shkurti, Florian},
  title     = {Model-Predictive Control via Cross-Entropy and
               Gradient-Based Optimization},
  booktitle = {Proceedings of the 2nd Conference on Learning
               for Dynamics and Control},
  series    = {Proceedings of Machine Learning Research},
  volume    = {120},
  pages     = {277--286},
  year      = {2020},
  publisher = {PMLR},
  url       = {https://proceedings.mlr.press/v120/bharadhwaj20a.html}
}

@misc{huang2021,
  author        = {Huang, Kevin and Lale, Sahin and Rosolia, Ugo
                   and Shi, Yuanyuan and Anandkumar, Anima},
  title         = {{CEM-GD}: Cross-Entropy Method with Gradient
                   Descent Planner for Model-Based Reinforcement Learning},
  year          = {2021},
  eprint        = {2112.07746},
  archivePrefix = {arXiv},
  primaryClass  = {cs.LG},
  doi           = {10.48550/arXiv.2112.07746},
  url           = {https://arxiv.org/abs/2112.07746}
}

@article{michelangeli1995,
  author  = {Michelangeli, P.-A. and Vautard, R. and Legras, B.},
  title   = {Weather Regimes: Recurrence and Quasi Stationarity},
  journal = {Journal of the Atmospheric Sciences},
  year    = {1995},
  volume  = {52},
  number  = {8},
  pages   = {1237--1256},
  doi     = {10.1175/1520-0469(1995)052<1237:WRRAQS>2.0.CO;2}
}

@article{moody1989,
  author  = {Moody, John and Darken, Christian J.},
  title   = {Fast Learning in Networks of Locally-Tuned Processing Units},
  journal = {Neural Computation},
  volume  = {1},
  number  = {2},
  pages   = {281--294},
  year    = {1989},
  doi     = {10.1162/neco.1989.1.2.281}
}

@article{schwenker2001,
  author  = {Schwenker, Friedhelm and Kestler, Hans A. and Palm, G{\"u}nther},
  title   = {Three Learning Phases for Radial-Basis-Function Networks},
  journal = {Neural Networks},
  volume  = {14},
  number  = {4},
  pages   = {439--458},
  year    = {2001},
  doi     = {10.1016/S0893-6080(01)00027-2}
}

@inproceedings{baumann2018deep,
  author    = {Baumann, Dominik and Zhu, Jia-Jie and
               Martius, Georg and Trimpe, Sebastian},
  title     = {Deep Reinforcement Learning for Event-Triggered Control},
  booktitle = {2018 IEEE Conference on Decision and Control (CDC)},
  pages     = {943--950},
  year      = {2018},
  doi       = {10.1109/CDC.2018.8619335}
}

@article{funk2021learning,
  author  = {Funk, Niklas and Baumann, Dominik and
             Berenz, Vincent and Trimpe, Sebastian},
  title   = {Learning event-triggered control from data
             through joint optimization},
  journal = {IFAC Journal of Systems and Control},
  volume  = {16},
  pages   = {100144},
  year    = {2021},
  doi     = {10.1016/j.ifacsc.2021.100144}
}

@misc{hansen2016,
  author        = {Hansen, Nikolaus},
  title         = {The {CMA} Evolution Strategy: A Tutorial},
  year          = {2016},
  publisher     = {arXiv},
  eprint        = {1604.00772},
  archivePrefix = {arXiv},
  doi           = {10.48550/arXiv.1604.00772}
}

@inproceedings{ros2008,
  author    = {Ros, Raymond and Hansen, Nikolaus},
  title     = {A Simple Modification in {CMA-ES} Achieving Linear Time and Space Complexity},
  booktitle = {Parallel Problem Solving from Nature -- {PPSN X}},
  series    = {Lecture Notes in Computer Science},
  publisher = {Springer Berlin Heidelberg},
  pages     = {296--305},
  year      = {2008},
  doi       = {10.1007/978-3-540-87700-4_30}
}

@article{williams1992,
  author  = {Williams, Ronald J.},
  title   = {Simple statistical gradient-following algorithms for connectionist reinforcement learning},
  journal = {Machine Learning}, volume = {8}, pages = {229--256}, year = {1992}}

@article{salimans2017,
  author  = {Salimans, Tim and Ho, Jonathan and Chen, Xi and Sidor, Szymon and Sutskever, Ilya},
  title   = {Evolution strategies as a scalable alternative to reinforcement learning},
  journal = {arXiv preprint arXiv:1703.03864}, year = {2017}}

@article{heidrichmeisner2009,
  author  = {Heidrich-Meisner, Verena and Igel, Christian},
  title   = {Neuroevolution strategies for episodic reinforcement learning},
  journal = {Journal of Algorithms}, volume = {64}, number = {4}, pages = {152--168}, year = {2009}}

@article{bradtke1996,
  author  = {Bradtke, Steven J. and Barto, Andrew G.},
  title   = {Linear Least-Squares Algorithms for Temporal Difference Learning},
  journal = {Machine Learning},
  volume  = {22},
  number  = {1--3},
  pages   = {33--57},
  year    = {1996},
  doi     = {10.1007/BF00114723}
}

@inproceedings{ota2020dimensionality,
  author    = {Ota, Kei and Oiki, Tomoaki and Jha, Devesh
               and Mariyama, Toshisada and Nikovski, Daniel},
  title     = {Can Increasing Input Dimensionality Improve
               Deep Reinforcement Learning?},
  booktitle = {Proceedings of the 37th International Conference
               on Machine Learning},
  series    = {Proceedings of Machine Learning Research},
  volume    = {119},
  pages     = {7424--7433},
  year      = {2020},
  publisher = {PMLR},
  url       = {https://proceedings.mlr.press/v119/ota20a.html}
}

@article{zhang2025intervene,
  author  = {Zhang, Wenbo and Cai, Hengrui},
  title   = {Where to Intervene: Action Selection in
             Deep Reinforcement Learning},
  journal = {Transactions on Machine Learning Research},
  year    = {2025},
  url     = {https://openreview.net/forum?id=D3au9XkWuy}
}

@article{nath2026,
  author  = {Nath, Pritthijit and Schemm, Sebastian and
             Moss, Henry and Haynes, Peter and
             Shuckburgh, Emily and Webb, Mark J.},
  title   = {Replacing Tunable Parameters in Weather and Climate
             Models With State-Dependent Functions Using
             Reinforcement Learning},
  journal = {Journal of Advances in Modeling Earth Systems},
  volume  = {18},
  number  = {8},
  pages   = {e2026MS005745},
  year    = {2026},
  doi     = {10.1029/2026MS005745},
  url     = {https://doi.org/10.1029/2026MS005745}
}

@inproceedings{haarnoja2018,
  author    = {Haarnoja, Tuomas and Zhou, Aurick and
               Abbeel, Pieter and Levine, Sergey},
  title     = {Soft Actor-Critic: Off-Policy Maximum Entropy
               Deep Reinforcement Learning with a Stochastic Actor},
  booktitle = {Proceedings of the 35th International Conference
               on Machine Learning},
  series    = {Proceedings of Machine Learning Research},
  volume    = {80},
  pages     = {1861--1870},
  year      = {2018},
  publisher = {PMLR},
  url       = {https://proceedings.mlr.press/v80/haarnoja18b.html}
}

@article{mnih2015,
  author  = {Mnih, Volodymyr and Kavukcuoglu, Koray and Silver, David and Rusu, Andrei A. and Veness, Joel and Bellemare, Marc G. and Graves, Alex and Riedmiller, Martin and Fidjeland, Andreas K. and Ostrovski, Georg and Petersen, Stig and Beattie, Charles and Sadik, Amir and Antonoglou, Ioannis and King, Helen and Kumaran, Dharshan and Wierstra, Daan and Legg, Shane and Hassabis, Demis},
  title   = {Human-Level Control through Deep Reinforcement Learning},
  journal = {Nature},
  year    = {2015},
  volume  = {518},
  number  = {7540},
  pages   = {529--533},
  doi     = {10.1038/nature14236}
}

@inproceedings{fujimoto2019,
  author    = {Fujimoto, Scott and Meger, David and Precup, Doina},
  title     = {Off-Policy Deep Reinforcement Learning without Exploration},
  booktitle = {Proceedings of the 36th International Conference on Machine Learning},
  series    = {Proceedings of Machine Learning Research},
  volume    = {97},
  pages     = {2052--2062},
  year      = {2019}
}

@article{levine2020offline,
  title   = {Offline Reinforcement Learning: Tutorial, Review, and Perspectives on Open Problems},
  author  = {Levine, Sergey and Kumar, Aviral and Tucker, George and Fu, Justin},
  journal = {arXiv preprint arXiv:2005.01643},
  year    = {2020},
  doi     = {10.48550/arXiv.2005.01643}
}

@article{hewing2020,
  author  = {Hewing, Lukas and Wabersich, Kim P. and Menner, Marcel and Zeilinger, Melanie N.},
  title   = {Learning-Based Model Predictive Control: Toward Safe Learning in Control},
  journal = {Annual Review of Control, Robotics, and Autonomous Systems},
  year    = {2020},
  volume  = {3},
  number  = {1},
  pages   = {269--296},
  doi     = {10.1146/annurev-control-090419-075625}
}

@misc{ikemoto2019,
  author        = {Ikemoto, Junya and Ushio, Toshimitsu},
  title         = {Model-free Control of Chaos with Continuous Deep Q-learning},
  year          = {2019},
  eprint        = {1907.07775},
  archivePrefix = {arXiv},
  doi           = {10.48550/arXiv.1907.07775}
}

\end{document}